\documentclass[aps,prl,twocolumn,epsf,epsfig,amsmath]{revtex4-2}

\usepackage[utf8]{inputenc}
\usepackage{latexsym}
\usepackage{hyperref}
\usepackage{times}
\usepackage{graphicx}
\usepackage{amsmath}
\usepackage{multirow}
\usepackage{amsthm}
\usepackage{dcolumn}
\usepackage{bm}
\usepackage{ textcomp }
\usepackage{color}
\usepackage{amssymb}
\usepackage{xcolor}
\usepackage{easyReview}
\usepackage{mathdots}
\usepackage{float}
\usepackage{lineno}
\usepackage{todonotes}
\usepackage{array}
\usepackage{braket}
\usepackage{orcidlink}
\usepackage{subcaption}
\usepackage{ragged2e}
\newcommand{\beq}{\begin{eqnarray}}
\newcommand{\eeq}{\end{eqnarray}}

\begin{document}
\title{Spin-charge separation in 1d Momentum-Mixing Hatsugai-Kohmoto}
\author{Amir Ibrahim$^{1}$\orcidlink{0009-0003-2557-2144}}
\author{Peizhi Mai} 
\author{Philip W. Phillips$^{1}$}
\email{dimer@illinois.edu}

\affiliation{$^1$Department of Physics and Institute of Condensed Matter Theory, University of Illinois at Urbana-Champaign, Urbana, IL 61801, USA}

\begin{abstract} 
Using the recently developed momentum-mixing Hatsugai-Kohmoto framework (MMHK)\cite{twisted}, we compute the spin and charge velocities in the 1D Hubbard model.  From just a 10-momentum mixing scheme over a wide range of doping and interaction strength, we obtain results for both velocities that differ by less than a few percent from exact Bethe ansatz.  Coupled with the recent benchmarks in 2D\cite{twisted,zeros}, accurate determination of the charge and spin velocities in 1D now establishes MMHK as an accurate versatile method for tackling strongly correlated physics regardless of the spatial dimension.

\end{abstract}
\date{}


\maketitle
Although the standard theory of metals has wide applicability, no remnant of it remains valid in one-dimension. In this case, the low-energy physics\cite{haldaneharmonic, haldaneluttinger} is not electron-like as in a Fermi liquid, but rather that of an emergent harmonic or bosonic fluid in which the spin and charge degrees of freedom decouple and move independently with unequal velocities.  Though the natural tool to treat this problem is bosonization\cite{essler, giamarchi}, spin-charge separation in a one-dimensional interacting fermionic system is well documented by extensive numerics\cite{schrieffer, kollath}, the exact Bethe ansatz\cite{haldanebethe} method and also experimentally\cite{expt1,expt2, expt3}.  The phenomenon has also been investigated in higher dimensions\cite{arjunwadkar, gu}, while recent work has demonstrated the possibility of selectively controlling spin and charge propagation through Floquet engineering \cite{Gao}. Consequently, the 1D physics of spin-charge separation serves as a stringent test of any method that claims to describe strongly correlated physics.

The recently formulated momentum-mixing Hatsugai-Kohmoto (MMHK)\cite{twisted} framework is one such method.  This scheme puts in all the momentum mixing absent from the simplified Hatsugai-Kohmoto (HK) model\cite{HK} which is entirely local in momentum space.  The trick is to group $N$ momenta into cells and then hybridize them.  To show the relationship with HK, simply rewrite the Hamiltonian as a sum over cells. The interaction will be identical to that of HK but with an additional cell index.  The momentum summation is now over a Brillouin zone reduced by a factor of $1/N$.  In an $N_s$-site system, if $N=N_s$, none of the momentum summation remains in the potential, thereby leading to the local-in-real-space Hubbard interaction.  In the cell basis, however, the kinetic energy term develops a twist.  Hence, MMHK is Hubbard with a twist\cite{ybp} which is identical to Hubbard based on the work of Watanabe\cite{watanabe}  which establishes that as long as a gap exists, two models related by a twist must have identical bulk properties.  We have shown previously\cite{twisted} that this procedure for the ground state energy converges rapidly as $1/N^2$ at half-filling which has a charge gap.  For gapless systems, no version of Watanabe's theorem exists.  It is this open question that we address here. Since exact results for Mottness are only known in 1d, the question of whether MMHK reproduces spin-charge separation for a relatively small $N$ is particularly relevant.

In this paper, we show that the (MMHK)\cite{twisted} platform accurately reproduces the spin and charge velocities of Bethe ansatz for the 1D Hubbard model. Using a clustering scheme comprised of $N =10$ momenta, we recover the thermodynamic Bethe ansatz excitation velocities to within a few percent accuracy. The recovery of these distinct collective excitation scales provides a stringent dynamical benchmark of the platform's ability to capture non-Fermi-liquid behavior. Together with recent benchmarks\cite{twisted,zeros,comp} in two dimensions for the spectral functions, thermodynamics, compressibilities, double occupancy, and magnetism, our results establish MMHK as a promising framework for studying strongly correlated systems across spatial dimensions.  In fact, the consilience between the MMHK and Bethe ansatz for both the spin and charge velocities  suggests some version of Watanabe's theorem for gapless systems.

Our formulation closely follows Ref. \cite{twisted}; for a more general treatment of momentum-space clustering schemes, see Ref. \cite{momentumcluster}. The starting point is the one-dimensional Hubbard model, described by the Hamiltonian,
\begin{equation}
    H = \sum_{k\sigma}(\epsilon_{k}-\mu)n_{k\sigma} + U\sum_{i}n_{i\uparrow}n_{i\downarrow}.
\end{equation}
Despite its innocuous appearance, the interaction term generally prevents exact solutions owing to the non-commutativity of the onsite and momentum degrees of freedom. In momentum space, the interaction couples all momenta and can be written as
\begin{equation}
    H_{\rm int}^{\rm Hub} = \frac{U}{N_{s}}\sum_{k,p,q\in BZ}c^{\dagger}_{k\uparrow}c^{\dagger}_{k+p\downarrow}c_{k+p+q\downarrow}c_{k-q\uparrow}.
\end{equation}
The MMHK framework is a means of interpolating between a model fully diagonal in momentum and Eq. (2). The starting point is the exactly solvable band HK model, 
\begin{align}
    H =\sum_{k\sigma}(\epsilon_{k}-\mu)n_{k\sigma} + U\sum_{k}n_{k\uparrow}n_{k\downarrow} = \sum_{k} H_{k}. 
\end{align}
The HK interaction term is diagonal in momentum and consequently nonlocal in real-space. Nevertheless, despite this non-locality, the HK model has been shown to constitute a stable quartic fixed point, stable under perturbing local interactions \cite{fixedpoint,nphk2}. This provides a natural starting point for approaching the Hubbard model by systematically incorporating momentum-scattering processes.
\begin{figure*}[t]
\centering
\makebox[\textwidth][c]{%
    \begin{subfigure}[b]{0.36\textwidth}
        \includegraphics[width=\linewidth]{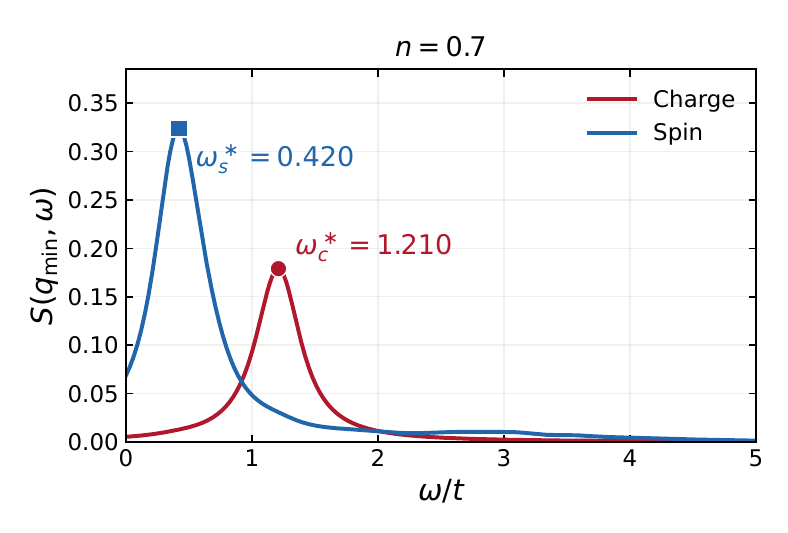}
        \caption{}
        \label{fig:1a}
    \end{subfigure}
    \hfill
    \begin{subfigure}[b]{0.36\textwidth}
        \includegraphics[width=\linewidth]{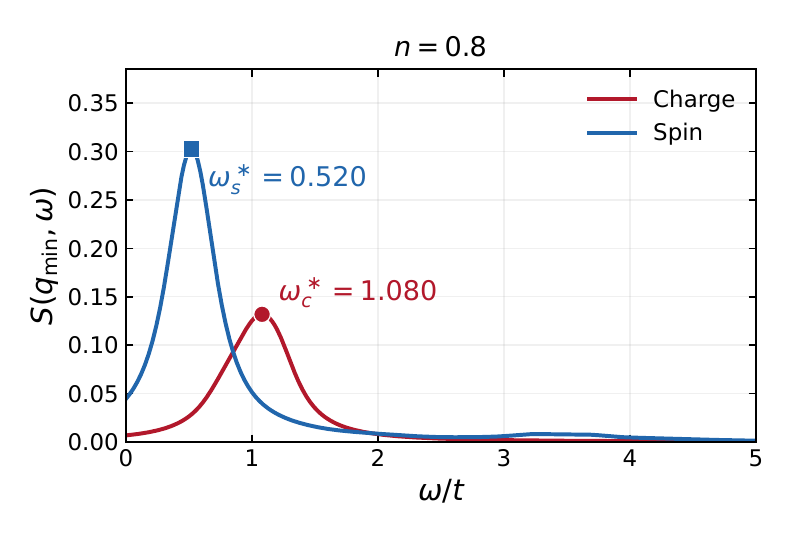}
        \caption{}
        \label{fig:1b}
    \end{subfigure}
    \hfill
    \begin{subfigure}[b]{0.36\textwidth}
        \includegraphics[width=\linewidth]{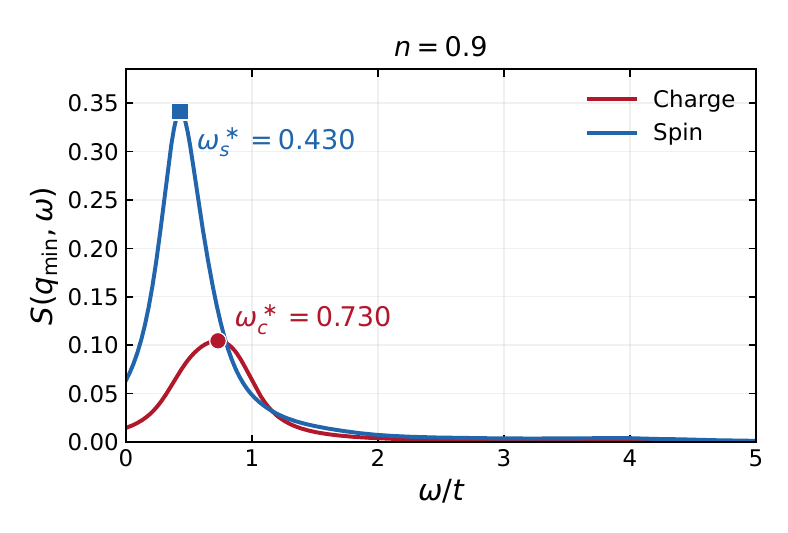}
        \caption{}
        \label{fig:1c}
    \end{subfigure}}
    \caption{\protect\justifying Dynamical charge (red) and spin (blue) structure 
    factors of the $N= 10$ MMHK model evaluated at the 
    minimum momentum transfer $q_0=2\pi/N$, with interaction strength $U/t = 8$ and densities 
    (a) $n=0.7$, (b) $n=0.8$, and (c) $n=0.9$. 
    We obtained the response functions by averaging over 50 
    boundary twists. The markers denote the dominant excitation 
    energies $\omega_c^*$ and $\omega_s^*$, from which the 
    charge and spin velocities are estimated as 
    $v_{c,s}\simeq\omega_{c,s}^*/q_0$. 
    As the density approaches half filling, the charge response 
    is progressively suppressed and shifts toward lower energies, 
    while the low-energy spin response remains pronounced.}
    \label{fig:velocities}
\end{figure*}

For $N$-MMHK, the Brillouin zone is partitioned into disjoint momentum clusters \(\mathcal C_k=\{k+2\pi n/N\}_{n=0}^{N-1}\), indexed by a set of momentum representatives in the reduced Brillouin zone, $k \in [-\frac{\pi}{N},\frac{\pi}{N})$. The $N$-MMHK interaction retains only the momentum-scattering terms in which all momenta reside on the same cluster.  By construction, all the momenta in a given cluster share the same reduced momentum quantum numbers, so the model retains exact solvability in the sense of being block diagonal in reduced momentum, with the one-body Hilbert space of each sector necessarily scaling by $N$. The procedure is similar to adding a staggered on-site potential, the difference being that MMHK uses nonlocal four-fermion terms which introduce correlation effects.

Using this momentum clustering scheme, we rewrite the interaction term as
\begin{equation}
    H_{\rm int}^{\rm MMHK} = \frac{U}{N}\sum_{k\in BZ}\sum_{p,q \in B_{n}}c^{\dagger}_{k\uparrow}c^{\dagger}_{k+p\downarrow}c_{k+p+q\downarrow}c_{k-q\uparrow},
\end{equation}
where $B_{n} = \set{\frac{2\pi n}{N}, n \in 0,...,N-1}$ defines the set of cluster-generating vectors. To exploit the reduced translation symmetry of the MMHK clustering scheme, define the basis $c_{k\alpha\sigma}$ through unitary transformation of the momentum degrees of freedom within the cluster
\begin{equation}
    c_{k\alpha\sigma} =\frac{1}{\sqrt{N}}\sum_{q\in B_{n}}c_{k+q \sigma}e^{-iqr_{\alpha}}.
\end{equation}
Here, \(r_\alpha\) labels the \(N\) auxiliary positions within the enlarged unit cell, chosen to implement the discrete Fourier transformation between the momentum cluster and "site" representations. In units of lattice spacing, we set $r_{\alpha} = \alpha$.
In terms of these variables, the MMHK interaction becomes
\begin{equation}
    H^{\rm MMHK}_{\rm int}= U\sum_{k\in \rm rBZ ,\alpha}n_{k \alpha \uparrow}n_{k\alpha\downarrow}.
\end{equation}
When all momentum mixing is included, the sum over momentum vanishes, and one recovers the local form of the Hubbard interaction. The unitary equivalence of this model to the twisted Hubbard Hamiltonian in the $N \rightarrow\infty$ limit is formally established in Ref \cite{ybp}. In this basis, the Hamiltonian for $N$-MMHK is 
\begin{equation}
\begin{aligned}
    H^{\rm MMHK} &= 
    \sum_{\substack{k\in \rm rBZ \\ \alpha\alpha'\sigma}}
    g_{\alpha\alpha'}(k)
    c^{\dagger}_{k\alpha\sigma}c_{k\alpha'\sigma}\\
    &\quad + U\sum_{\substack{k\in \rm rBZ \\ \alpha}}
    n_{k\alpha\uparrow}n_{k\alpha\downarrow}
    - \mu \sum_{\substack{k\in \rm rBZ \\ \alpha\sigma}}n_{k\alpha \sigma}.
\end{aligned}
\end{equation}
For each $k$-point in the reduced Brillouin zone, the Hamiltonian $H_{k}$ is unitarily equivalent to an $N$-site Hubbard ring with the twisted boundary condition $\theta_{k} = Nk$, which follows from the clustering scheme defined previously, \(\mathcal C_k=\{k+2\pi n/N\}_{n=0}^{N-1}\). This unitary correspondence between each $H_{k}$ and the twisted Hubbard ring provides a natural interpretation of the MMHK response. Although each independent sector is comprised of only $N$  momenta,  the reduced momentum label parametrizes a family of boundary twists, corresponding to a shift in the allowed single-particle momenta $p_{m} = k + \frac{2\pi m}{N}$. Averaging the dynamical structure factors over the boundary twists leads directly to the respsonse in MMHK.  This procedure samples distinct interacting finite-size spectra, with the averaging thereby mitigating sensitivity to the particular boundary conditions of any individual cluster.  

\begin{figure*}[t]
    \centering
    \includegraphics[width=\textwidth]{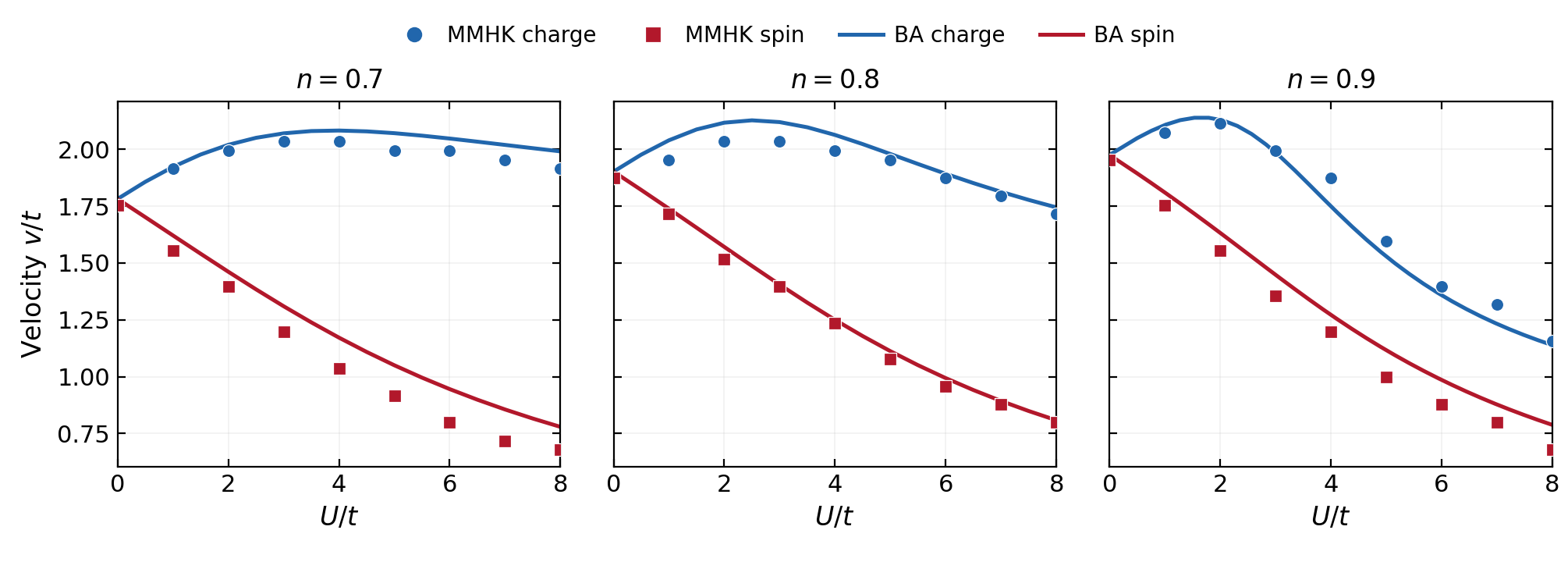}
    \caption{\protect\justifying Interaction dependence of the charge and spin 
    velocities extracted from the dynamical structure factors 
    of the $N=10$ MMHK model, compared with the exact 
    thermodynamic-limit Bethe ansatz results for the 
    one-dimensional Hubbard model at densities $n=0.7$, 
    $0.8$, and $0.9$. Blue circles and red squares denote 
    the MMHK charge and spin velocities, respectively, while 
    the corresponding solid curves represent the Bethe ansatz 
    results. The MMHK calculation reproduces both the monotonic 
    suppression of the spin velocity with increasing interaction 
    strength and the non-monotonic interaction dependence of the 
    charge velocity.}
    \label{fig:velocity_comparison}
\end{figure*}

Our interest is in the charge and spin densities, which probe distinct collective excitations of the interacting system. In the Luttinger-liquid regime, the corresponding low-energy spectral features disperse linearly with momentum, with characteristic velocities \(v_c\) and \(v_s\), respectively. The separation of these velocities provides a dynamical signature of spin-charge separation.
To study the corresponding spin and charge excitations in MMHK, we construct the local density operators of the equivalent Hubbard ring in the following basis,
\begin{equation}
\rho_{k\sigma}(q_{n}) = \frac{1}{\sqrt{N}}\sum_{\alpha=0}^{N-1}e^{iq_{n}\alpha}n_{k\alpha\sigma}.
\end{equation}
The density operator defined on each equivalent Hubbard ring acts entirely within a single momentum cluster and admits discrete momentum transfers $q_n=2\pi n/N$.
Writing spin and charge combinations of the densities $\rho_{c/s} = \frac{1}{\sqrt{2}}(\rho_{\uparrow} \pm \rho_{\downarrow}) $, we consider the dynamical spin and charge structure factors,
\begin{equation}
S_{c/s}(q,\omega;k)
= -\frac{1}{\pi }\operatorname{Im}
\left\langle 
\rho_{c/s}^{\dagger}(q)
\frac{1}{\omega+i\eta+E_0(k)-H_k}
\rho_{c/s}(q)
\right\rangle_{0}, 
\end{equation}
at zero temperature. We obtain the final result by averaging over all twists and taking $\overline{S}_{c/s}(q,\omega) = \frac{1}{N_{k}}\sum_{k}S_{c/s}(q,\omega;k)$. This quantity is computed accurately using exact diagonalization and the Lanczos algorithm. 

The spin and charge structure factors evaluated at the smallest momentum transfer are plotted for several densities in Fig. (\ref{fig:velocities}). There is a prominent charge peak which is progressively suppressed as $n$ approaches half filling, whereas the spin response remains prominent. This contrasting behavior is consistent with the approach to the half-filled Mott insulating state, where charge excitations are gapped and low-energy spin dynamics persist.  

Although distinct spin and charge responses are a generic feature of interacting systems, spin-charge separation itself refers to a stronger property specific to the one-dimensional Hubbard model \cite{schrieffer}. In the metallic Luttinger-liquid regime, the low energy theory can be written in bosonized form as $H = H_c + H_{s}$, where the charge and spin sectors disperse linearly with different characteristic velocities, $v_{c/s}$. In the following section, we examine whether the spectral features obtained from MMHK reproduce these velocities. By identifying the low-energy peak frequencies at $q_{0}$, we construct twist-averaged, finite-size estimates of $v_{c}$ and $v_{s}$, which are compared below with the exact thermodynamic Bethe-ansatz predictions.

The spin and charge velocities are extracted via the slopes of the low-energy dispersing features in the dynamical spin and charge structure factors, respectively. Given $S(q,\omega)$, one can take 
\begin{equation}
    v_{c/s} = \lim_{q \rightarrow 0^{+}}\frac{\omega^{*}_{c/s}(q)}{q}
\end{equation}
where $\omega^{*}_{c/s}(q)$ is the frequency corresponding to the first local maximum of $S_{c/s}(q,\omega)$. In MMHK, the $q \rightarrow0$ limit is omitted and Eq. (10) is evaluated at the minimum nonzero wave vector allowed within the finite cluster, $q_{0}=\frac{2\pi}{N}$. 

\begin{figure*}[!t]
    \centering
    \includegraphics[width=0.7\textwidth]{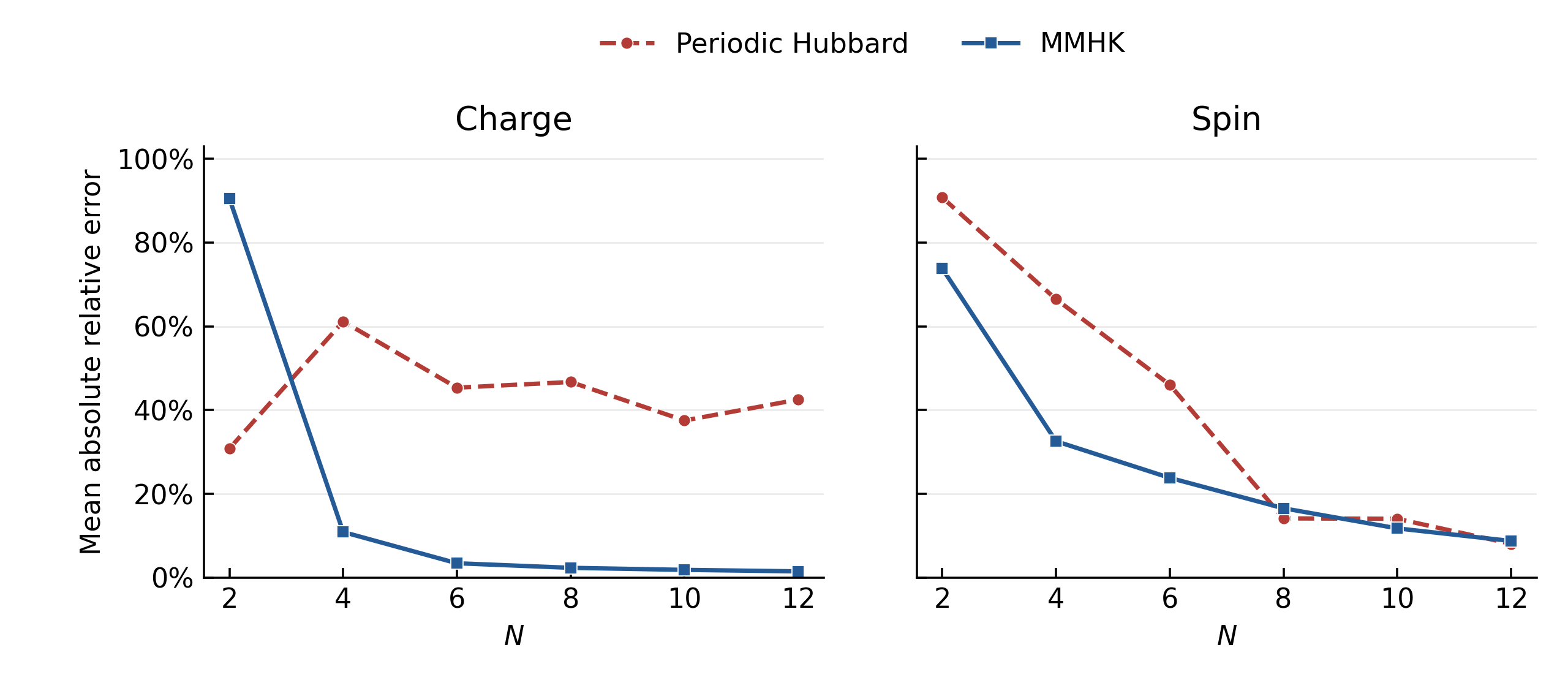}
    \caption{\protect\justifying Finite-size convergence of the charge (left) and 
    spin (right) velocities toward their thermodynamic-limit 
    Bethe ansatz values for the MMHK model (blue squares, 
    solid lines) and the conventional Hubbard chain with 
    periodic boundary conditions (red circles, dashed lines). 
    The mean absolute relative error is evaluated over 
    nonzero interaction strengths $U/t$ ranging from 1 to 12. 
    Both calculations employ the same momentum 
    transfer $q_0=2\pi/N$ for the extraction of the collective 
    mode velocities and use density $n = \frac{N-1}{N}$. The MMHK construction exhibits substantially 
    improved convergence in the charge sector and a more modest 
    improvement in the spin sector. }
    \label{fig:velocity_convergence}
\end{figure*}

To benchmark our results, we compare the finite-size MMHK spin and charge velocities for $N = 10$ against the velocities obtained from the exact Bethe-ansatz solution. The charge rapidity distribution $\rho(k)$ and dressed-energy derivative $f(k)$ satisfy \cite{essler}
\beq
    \rho(k) = \frac{1}{2\pi} + \cos k\int_{-Q}^{Q}dk' R(\sin k - \sin k')\rho(k'),
\eeq
where,
\begin{equation}
    f(k) = 2t\sin k  + \cos k\int_{-Q}^{Q}dk' R(\sin k - \sin k')f(k')
\end{equation}
and
\begin{equation}
    R(x) = \frac{1}{\pi}\int_{0}^{\infty}d\omega\frac{\cos (\omega x)}{1 + e^{U\omega /2}}, \qquad n = \int_{-Q}^{Q} \rho(k) dk.
\end{equation}
The corresponding velocities are
\begin{equation}
v_c=\frac{f(Q)}{2\pi\rho(Q)},
\qquad
v_s=\frac{\int_{-Q}^{Q}dk\,e^{\pi\sin k/(2u)}f(k)}
{2\pi\int_{-Q}^{Q}dk\,e^{\pi\sin k/(2u)}\rho(k)}.
\end{equation}
We solve these integral equations numerically at fixed electron density using Gauss–Legendre quadrature, obtaining the exact thermodynamic-limit velocities used for comparison.

Fig. (\ref{fig:velocity_comparison}) compares the spin and charge velocities extracted from MMHK with the thermodynamic Bethe-ansatz predictions for electron densities ($n=0.7,0.8,0.9$). As is evident, the MMHK results reproduce the correct interaction dependence of the two excitation velocities. In particular, the spin velocity decreases with increasing $U/t$, whereas the charge velocity exhibits a non-monotonic dependence on the interaction strength. This agreement extends across the range of densities considered, demonstrating that the finite-cluster dynamical response captures the characteristic low-energy scales of both collective excitations.

Remarkably, this agreement is obtained using clusters of only $N = 10$ momenta. Although averaging over twisted boundary conditions samples different finite-size spectra, the momentum transfer remains restricted to $q_{n} = \frac{2\pi n}{N}$. Consequently, the extracted velocities are finite-momentum estimates, rather than derivatives evaluated in the strict $q \rightarrow 0$ limit. Their agreement with the thermodynamic Bethe-ansatz velocities therefore provides a nontrivial benchmark of the MMHK construction. 

To elucidate the advantage of MMHK over conventional real-space clusters, in Fig. (\ref{fig:velocity_convergence}), we compare the relative errors in the charge and spin velocities, respectively, extracted from MMHK and the periodic Hubbard ring at equivalent cluster sizes and fillings. Although the momentum transfer $q_0=2\pi/N$ is identical in both calculations, the MMHK results exhibit improved agreement relative to the thermodynamic Bethe-ansatz velocities. This improvement is particularly pronounced in the charge sector, where the error obtained from the periodic ring exhibits a non-monotonic dependence on $N$ and remains substantial even at $N=10$, whereas the corresponding MMHK error decreases systematically to approximately $2\%$. Since the momentum-transfer resolution is identical in both models, the improved agreement with Bethe ansatz demonstrates the effectiveness of twist averaging in mitigating finite-size effects in the collective response.

In closing, we have demonstrated that the MMHK framework quantitatively captures the characteristic low-energy excitation scales of the one-dimensional Hubbard model with minimal computational expenditure, namely just at 10 momentum mixing. That the distinct spin and charge velocities of a Luttinger liquid can be recovered by retaining only a modest subset of the momentum-scattering processes of the full Hubbard interaction is particularly striking.   A distinct possibility this work suggests is an extension of Watanabe's theorem for gapless systems.  Since the form of the HK interaction obtains at each level of momentum mixing, these results, reiterate that HK anchors the fixed point\cite{nphk2,fixedpoint} for the non-Fermi liquid physics observed here as argued previously.  Furthermore, the improved convergence relative to conventional real-space cluster diagonalization highlights the utility of approaching the Hubbard model from a momentum-space rather than a real-space starting point. The recovery of Luttinger-liquid phenomenology within this framework establishes that a momentum-space truncation of the Hubbard interaction can faithfully capture emergent collective dynamics far from the Fermi-liquid fixed point.  It is the fixed-point structure\cite{nphk2,fixedpoint} of HK that makes this possible.

\textbf{Acknowledgements} 
P.M. was supported by the U.S.~Department of Energy, Office of Science, Office of Basic Energy Sciences, under Award Number DE-SC0022311. PWP also acknowledges NSF DMR-2111379 for partial funding of this work.  We also thank Yuhao Ma for his characteristically level-headed remarks on the charge susceptibility.




\bibliography{sc}
\end{document}